\documentclass[10pt,conference]{IEEEtran}
\usepackage{url}

\usepackage{amsmath,amssymb,amsfonts}
\usepackage{algorithmic}
\usepackage{graphicx}
\usepackage{textcomp}
\usepackage{xcolor}
\usepackage{listings}
\usepackage{subcaption}
\usepackage{colortbl}
\usepackage{booktabs}
\usepackage{multirow}
\usepackage{arydshln}
\usepackage{orcidlink}
\usepackage{makecell}
\usepackage{tcolorbox}
\usepackage{balance}
\def\BibTeX{{\rm B\kern-.05em{\sc i\kern-.025em b}\kern-.08em
    T\kern-.1667em\lower.7ex\hbox{E}\kern-.125emX}}
\hypersetup{hidelinks}

\begin{document}

\title{Mitigating Non-Determinism in LLM-Based Judges through Ensembling}

\author{
 \IEEEauthorblockN{Aayush Garg}
 \IEEEauthorblockA{
 \textit{Luxembourg Institute of Science}\\\textit{ and Technology (LIST)}\\
 \href{mailto:aayush.garg@list.lu}{aayush.garg@list.lu}
 }
 \and
\IEEEauthorblockN{Jordi Cabot}
\IEEEauthorblockA{
\textit{Luxembourg Institute of Science}\\\textit{ and Technology (LIST)}\\
 \href{mailto:jordi.cabot@list.lu}{jordi.cabot@list.lu}
}
\and
\IEEEauthorblockN{Renzo Degiovanni}
\IEEEauthorblockA{
\textit{Luxembourg Institute of Science}\\\textit{ and Technology (LIST)}\\
 \href{mailto:renzo.degiovanni@list.lu}{renzo.degiovanni@list.lu}
}
}

\maketitle

\begin{abstract}
LLMs are increasingly employed as automated judges to assess the correctness of software artifacts. However, LLMs exhibit non-deterministic behavior. The same judge, given the same input, can produce conflicting verdicts across repeated executions. This non-determinism can result in both missed defects and false alarms, reducing the trustworthiness of single-judge designs in practice. In this paper, we investigate whether ensembling multiple LLM-based judges can mitigate this non-determinism. We evaluate 17 LLMs across two capacity tiers (small and large) from four provider families (OpenAI, Meta, DeepSeek, and MistralAI) and compare three aggregation strategies for collapsing repeated judgments into a single verdict, namely averaging, majority voting, and strict agreement. We conduct our experiment on a dataset of 2,071 structured questions with known ground truth, drawn from ScienceQA. We further construct 2-judge and 3-judge ensembles under systematic diversification strategies, including within-family, within-tier, and across-family configurations. Our results show that strict agreement is consistently the most effective aggregation strategy across all configurations studied. For single judges, agreement improved the average F1 by approximately +0.12, while majority voting improved it by only +0.02. For 3-judge ensembles within families, the median F1 increased from 0.57 to 0.80 under agreement. For across-family ensembles, it increased from 0.53 to 0.79. Within tiers, agreement raised the median F1 from 0.41 to 0.70 for small-tier ensembles and from 0.62 to 0.85 for large-tier ensembles. These findings indicate that agreement-based ensemble designs offer a practical and effective approach to improve the trustworthiness of LLM-based judging.
\end{abstract}

\section{Introduction}
\label{sec:introduction}

\textbf{Large Language Models~(LLMs)} are increasingly employed as automated judges to assess the correctness of artifacts produced by other models or by automated pipelines~\cite{ZhengLLMAsJudge,chiang_can_2023,gu2025surveyllmasajudge}. In software engineering, LLM-based judges have been adopted for tasks such as code review, test oracle generation, and specification conformance checking~\cite{LLMsurvey,WangHCLWW2024}. These judges typically receive a structured input and produce a verdict on whether the artifact satisfies a given correctness property. However, LLMs are known to produce hallucinations and unsupported claims~\cite{LLMHallucinationsSurvey,ji_survey_2023,bai2025hallucination}, and they exhibit non-deterministic behavior~\cite{gu2025surveyllmasajudge,SinghThakur}. The same judge, given the same input, can produce conflicting verdicts across repeated executions. This non-determinism introduces two categories of errors. A defect that is correctly identified in one execution may go undetected in another, resulting in a \textbf{False Negative~(FN)}. Conversely, a correct artifact may be incorrectly flagged, resulting in a \textbf{False Positive~(FP)}. Both types of errors reduce the trustworthiness of LLM-based judging in practice.

One approach to mitigate this non-determinism is repeated querying, where the same judge is executed multiple times and the resulting verdicts are aggregated into a single decision~\cite{ZhengLLMAsJudge}. A complementary approach is ensembling, where multiple judges with potentially different failure patterns are combined to produce a collective verdict~\cite{kong_demystifying_2025}. Prior work has explored both repeated querying and model ensembles in broader evaluation contexts~\cite{WangVBB2022,SallouDP2024}. However, it remains unclear how different aggregation strategies perform when applied to LLM-based judging. It is also not established whether systematic diversification of ensemble composition leads to measurable improvements in trustworthiness. Furthermore, the conditions under which the additional computational cost of these strategies is justified have not been sufficiently studied.

In this paper, we investigate these questions through a controlled empirical study. We evaluate 17 LLMs across two capacity tiers (small and large) from four provider families (OpenAI, Meta, DeepSeek, and MistralAI). We conduct our experiment on a dataset of 2,071 structured questions with known ground truth, drawn from ScienceQA~\cite{ScienceQA}. Each judge is executed three times on the same input, and we compare three aggregation strategies for collapsing repeated judgments into a single verdict, namely averaging, majority voting, and strict agreement. We further construct 2-judge and 3-judge ensembles under systematic diversification strategies, including within-family, within-tier, and across-family configurations.

Our results show that strict agreement is consistently the most effective aggregation strategy across all configurations studied. For single judges, agreement improved the average F1 by approximately +0.12, while majority voting improved it by only +0.02. For 3-judge ensembles within families, the median F1 increased from 0.57 to 0.80 under agreement. For across-family ensembles, it increased from 0.53 to 0.79. Within tiers, agreement raised the median F1 from 0.41 to 0.70 for small-tier ensembles and from 0.62 to 0.85 for large-tier ensembles. These findings indicate that agreement-based ensemble designs offer a practical and effective approach to improve the trustworthiness of LLM-based judging.

The remainder of this paper is organized as follows. Section~\ref{sec:background} discusses the background and related work. Section~\ref{sec:methodology} describes our methodology. Section~\ref{sec:experimental_setup} presents the experimental setup. Section~\ref{sec:results} reports the results. Section~\ref{sec:discussion} presents the discussion. Section~\ref{sec:threats} addresses threats to validity. Section~\ref{sec:conclusion} concludes the paper.

\section{Background}
\label{sec:background}
This section reviews the prior work that motivated our study. We first discuss the LLM-as-a-judge paradigm and its known limitations. We then examine the problem of non-determinism in LLM judgments. Finally, we review ensemble approaches and aggregation strategies that have been proposed to improve the trustworthiness of LLM-based judging.

\subsection{LLM-as-a-Judge}
The LLM-as-a-judge paradigm uses an LLM to produce a structured verdict on whether a given artifact satisfies a specified property~\cite{ZhengLLMAsJudge,Chirkova,LiJHBZTBJCWSCL25}. This paradigm has gained traction because it enables scalable, automated assessment without requiring manual inspection of every artifact. Prior studies have reported that LLM judges can correlate with human judgments in several settings~\cite{chiang_can_2023,zheng_judging_2023}, which has made them appealing for semi-automated assessment workflows.

In software engineering, LLM-based judges have been adopted for tasks such as code review, test oracle generation, and specification conformance checking~\cite{LLMsurvey,WangHCLWW2024,abs-2510-24367,WangGGFCX25}. This adoption is motivated by the growing use of LLMs to generate software artifacts, such as vulnerability patches~\cite{KhanGGT26,KhanGT25}, whose correctness must be assessed at scale. More broadly, LLM judges have been used to assess the quality of model-generated content across domains, including structured questions, summaries, and translations~\cite{gu2025surveyllmasajudge,kim2025comparing,tan2024review}. In these settings, a judge typically receives a structured input and returns a binary or graded verdict along with a justification.

However, the literature has identified important limitations of LLM-based judges. Surveys and empirical studies have highlighted bias, sensitivity to prompt design, and inconsistency when the same artifact is judged multiple times~\cite{gu2025surveyllmasajudge,SinghThakur,abs-2512-16041,YeWHCZMGG0CC025}. LLMs are also known to produce hallucinations and unsupported claims~\cite{LLMHallucinationsSurvey,ji_survey_2023,bai2025hallucination}. These limitations are particularly concerning when LLM judges are used in automated pipelines where the verdicts directly influence downstream decisions. The usefulness of a judge depends not only on whether it can produce plausible assessments, but also on whether those assessments remain stable across repeated use.

\subsection{Non-Determinism in LLM Judgments}
A recurring concern in LLM-based judging is that the same model can produce different outputs across repeated executions on the same input~\cite{gu2025surveyllmasajudge,SinghThakur,HaldarH25,OuyangZHW25}. This non-determinism means that a single judge may not always produce a stable verdict for an identical artifact. In binary judging tasks, this instability introduces two categories of errors. A defect that is correctly identified in one execution may go undetected in another, resulting in an FN. Conversely, a correct artifact may be incorrectly flagged, resulting in an FP. Both types of errors reduce the trustworthiness of single-judge designs.

Prior work has studied non-determinism primarily in the context of text generation and reasoning tasks~\cite{kong_demystifying_2025,abs-2502-20747}. However, the effect of non-determinism on binary judging tasks has received less attention. In binary judging, even small fluctuations in model confidence can flip the final verdict, making the consequences of non-determinism more direct than in open-ended generation tasks. Repeated querying has been proposed as one way to expose this variability, where the same judge is executed multiple times and the results are aggregated into a single decision~\cite{ZhengLLMAsJudge}. This approach can reveal the extent of instability, but the choice of aggregation strategy determines how effectively the instability is mitigated.

\subsection{Ensembles and Aggregation Strategies}
Beyond repeated querying of a single judge, different LLMs often fail on different inputs and may capture different signals~\cite{gorgun2024exploring,kong_demystifying_2025}. This complementarity suggests that combining multiple judges can improve defect coverage compared to relying on a single model. Similar complementarity has been observed in software engineering tasks, where different LLMs succeed on different instances~\cite{GargKDT26}. Prior work on model ensembles has shown that combining models with different strengths can yield more stable and trustworthy performance than individual models across several evaluation settings~\cite{Dietterich00,WangVBB2022,WangXLZLTYW2024,SallouDP2024}. However, recent work has also shown that correlated errors among judges can reduce the effective diversity of multi-judge panels~\cite{abs-2605-29800}.

Ensembles can be organized in systematic ways. LLMs can be combined within the same provider family or across different families, and they can also be grouped by capacity tiers~\cite{DegiovanniCabot2025,DegiovanniMCCC2026}. These design choices make it possible to study whether diversification leads to measurable improvements, and under which conditions the additional computational cost is justified.

The aggregation strategy determines how individual judgments are collapsed into a single verdict. Common strategies include averaging, majority voting, and strict agreement~\cite{ZhengLLMAsJudge,gu2025surveyllmasajudge}. Averaging computes the mean of the individual scores. Majority voting assigns the verdict supported by the majority of judges. Strict agreement requires all judges to agree before accepting a verdict. These strategies differ in how conservatively they treat disagreement among judges, with strict agreement being the most conservative. Prior work has explored majority voting extensively in the context of self-consistency for LLM reasoning~\cite{0002WSLCNCZ23}, and recent work has proposed replacing single judges with diverse panels of models~\cite{abs-2404-18796}. However, the comparative effectiveness of these strategies when applied to LLM-based judging across different ensemble compositions has not been systematically studied.

\section{Methodology}
\label{sec:methodology}
This section describes our approach for studying how repeated querying and ensembling can mitigate non-determinism in LLM-based judges. We first define the scope and the LLMs considered in the study, then describe how we handled repeated querying and ensemble construction, and finally explain the aggregation rules.

\begin{table}[t]
\centering
\caption{LLM judges used in our study, with their provider, capacity tier, and family labels used in the repeated-querying and ensemble analyses.}
\resizebox{0.49\textwidth}{!}{%
\begin{tabular}{llll}
Model & Provider & Tier & Family \\
\toprule
GPT35Turbo1106 & OpenAI & large & GPT \\
GPT4o & OpenAI & large & GPT \\
GPT4oMini & OpenAI & small & GPT \\
GPT4Turbo & OpenAI & large & GPT \\
DeepSeekR1Llama70 & DeepSeek & large & \makecell[l]{DeepSeek-\\R1-Distill} \\
DeepSeekR1Llama8 & DeepSeek & small & \makecell[l]{DeepSeek-\\R1-Distill} \\
DeepSeekR1Qwen32 & DeepSeek & large & \makecell[l]{DeepSeek-\\R1-Distill} \\
DeepSeekR1Qwen7 & DeepSeek & small & \makecell[l]{DeepSeek-\\R1-Distill} \\
Llama3170Instruct & Meta & large & Llama \\
Llama318Instruct & Meta & small & Llama\\
Llama3370Instruct & Meta & large & Llama \\
Llama370Instruct & Meta & large & Llama \\
Llama38Instruct & Meta & small & Llama \\
Mistral7B02Instruct & MistralAI & small & Mistral \\
Mistral7B03Instruct & MistralAI & small & Mistral \\
Mixtral8x22B01Instruct & MistralAI & large & Mistral \\
Mixtral8x7B01Instruct & MistralAI & large & Mistral \\
\bottomrule
\end{tabular}
}
\label{tab:models}
\end{table}

\subsection{Scope}
We focused on binary correctness judging of structured artifacts. Each judge received a structured input and produced a binary verdict, either \texttt{correct} or \texttt{incorrect}, along with a short justification. The verdict indicated whether the artifact satisfied its specified correctness property. We studied correctness in isolation because it is the most fundamental property for automated judging, and because it allowed us to evaluate judge performance against a known ground truth.

\subsection{LLM Judges}
We evaluated 17 LLM judges, listed in \textbf{Table~\ref{tab:models}}. The selected judges covered multiple providers, families, and capacity tiers so that we could investigate both repeated querying of the same judge and the effect of combining judges with different characteristics. This diversity was important because a practical judging design cannot rely on a single LLM family alone.

Each judge received the same structured input and the same prompt format. The judge then returned a binary verdict along with a short justification so that flagged artifacts could later be inspected by a human reviewer. To keep the comparison consistent across judges, we used the same prompt structure and the same output format for all models. We then normalized the returned text into a binary label and used these labels for all subsequent analyses.

\subsection{Repeated Querying for Non-Determinism}
Since LLM judges can return different decisions for the same input across repeated calls, we evaluated each single-judge configuration with three independent runs. This allowed us to observe how much decision variability affected judging performance, and whether collapsing repeated judgments could improve trustworthiness.

For each judge, we report three views of performance. First, we report the \emph{3-runs average}, which is the mean F1 score across the three runs and served as a descriptive baseline for repeated execution. Second, we applied \emph{majority voting}, where the final verdict was the label predicted by at least two of the three runs. Third, we applied \emph{agreement}, where the final verdict was accepted as \texttt{correct} only when all three runs returned the same label. When the three runs did not agree, we treated the artifact as \texttt{incorrect}. This made agreement stricter than majority voting and reflected a more conservative judging policy. We studied these three views because they represented practical ways to handle non-deterministic judgments. The comparison also helped us understand the trade-off between trustworthiness and cost, since repeated querying required three times more calls than a single execution.

\subsection{Ensemble Construction}
We constructed ensembles by combining multiple LLM judges and examined how diversification choices affected judging performance. We considered two ensemble sizes. We formed \textbf{2-judge ensembles} by pairing two distinct judges and \textbf{3-judge ensembles} by combining three distinct judges. We organized these ensembles along two diversification dimensions. \textbf{Family} refers to the LLM provider group, namely OpenAI, DeepSeek, Meta, or Mistral. \textbf{Tier} refers to LLM capacity, using the small and large categories defined in Table~\ref{tab:models}.

Using these dimensions, we constructed three main ensemble configurations. We studied \textbf{within-family} ensembles, where all LLMs came from the same family, \textbf{within-tier} ensembles, where LLMs were drawn from the same tier, and \textbf{across-family} ensembles, where LLMs were drawn from different families. For 2-judge ensembles, we also distinguished \textbf{same-tier} and \textbf{mixed-tier} pairings. This organization allowed us to examine whether diversification within a provider, within a capacity band, or across providers was associated with stronger and more stable judging performance.

\subsection{Aggregation Rules}
We converted the individual judge decisions into a single ensemble decision using aggregation rules. For \textbf{agreement}, the ensemble predicted \texttt{correct} only when all members returned \texttt{correct}. In all other cases, it predicted \texttt{incorrect}. We used this rule as a stricter aggregation policy that could reduce unstable or conflicting judgments. For \textbf{majority voting}, which we applied to 3-judge ensembles, the ensemble predicted the label supported by at least two judges. This rule was less strict than agreement and allowed the ensemble to return \texttt{correct} even when one judge disagreed.

For each ensemble configuration, we repeated the evaluation three times and report results using the same three-run summaries as in the single-judge setting. In this case, agreement and majority were applied at the ensemble level rather than at the level of an individual judge. This allowed us to compare single judges and ensembles under a consistent aggregation framework.

\section{Experimental Setup}
\label{sec:experimental_setup}
In this section, we first present the research questions that guided the study, then describe the dataset, the controlled defect injection procedure, and the evaluation metrics.

\subsection{Research Questions}
We investigated how repeated querying and ensembling affected the performance and trustworthiness of LLM-based judges across different aggregation and diversification strategies.

Non-determinism means that a single LLM judge can produce different verdicts for the same input across repeated executions. Repeated querying can expose this variability, but the aggregation strategy used to collapse the repeated verdicts determines whether the variability is effectively mitigated.

\textbf{RQ1. \emph{How does repeated querying with different aggregation strategies affect single-judge performance?}}

Judges from the same provider family may share training characteristics but still differ in capacity and behavior. Combining them into ensembles can reveal whether complementarity emerges even under limited diversification.

\textbf{RQ2. \emph{How do ensembles within the same family affect judging performance under different aggregation strategies?}}

LLM capacity may influence both individual and ensemble performance. Comparing ensembles within the small and large tiers can reveal whether capacity-level grouping leads to systematically different outcomes.

\textbf{RQ3. \emph{How does capacity tier affect ensemble performance across aggregation strategies?}}

Judges from different provider families may exhibit complementary failure patterns. Cross-family ensembles can test whether broader diversification leads to stronger and more stable judging performance.

\textbf{RQ4. \emph{How does cross-family diversification affect ensemble performance and which aggregation strategy is the most effective?}}

\subsection{Dataset}
We conducted our experiment on a text-only subset of structured questions drawn from \textit{ScienceQA}~\cite{ScienceQA}. We focused on questions that contain only textual information, which yielded 2,071 questions. For each question, \textit{ScienceQA} provides the question stem, the answer options, and the designated correct answer, together with supporting context in the form of a textual passage. The dataset also includes optional fields such as a hint and a justification.

We treated the original questions as ground-truth correct and used them to estimate false alarms. We also created ground-truth incorrect questions through a controlled defect injection procedure described in the following sub-section.

\subsection{Defect Injection}
\label{sec:defect_injection}
We created incorrect artifacts through a controlled transformation that targeted correctness. For each question, we generated one mutated variant by selecting one of the distractor options as the designated correct answer, while keeping the question stem, answer options, and any provided context unchanged. This transformation was intended to break correctness while preserving the overall structure of the artifact. We treated the resulting mutants as ground-truth incorrect and the original questions as ground-truth correct for evaluation. Injecting artificial defects to obtain ground-truth faulty artifacts is a well-established practice in mutation testing~\cite{OjdanicGKDP23,GargODCPT23,OjdanicKGDPT23,GargDMCAPT23}, and has been shown to resemble real defects~\cite{GargDPT24}.

\begin{figure*}[t]
  \centering
  \resizebox{0.99\textwidth}{!}{
  \includegraphics[width=\columnwidth]{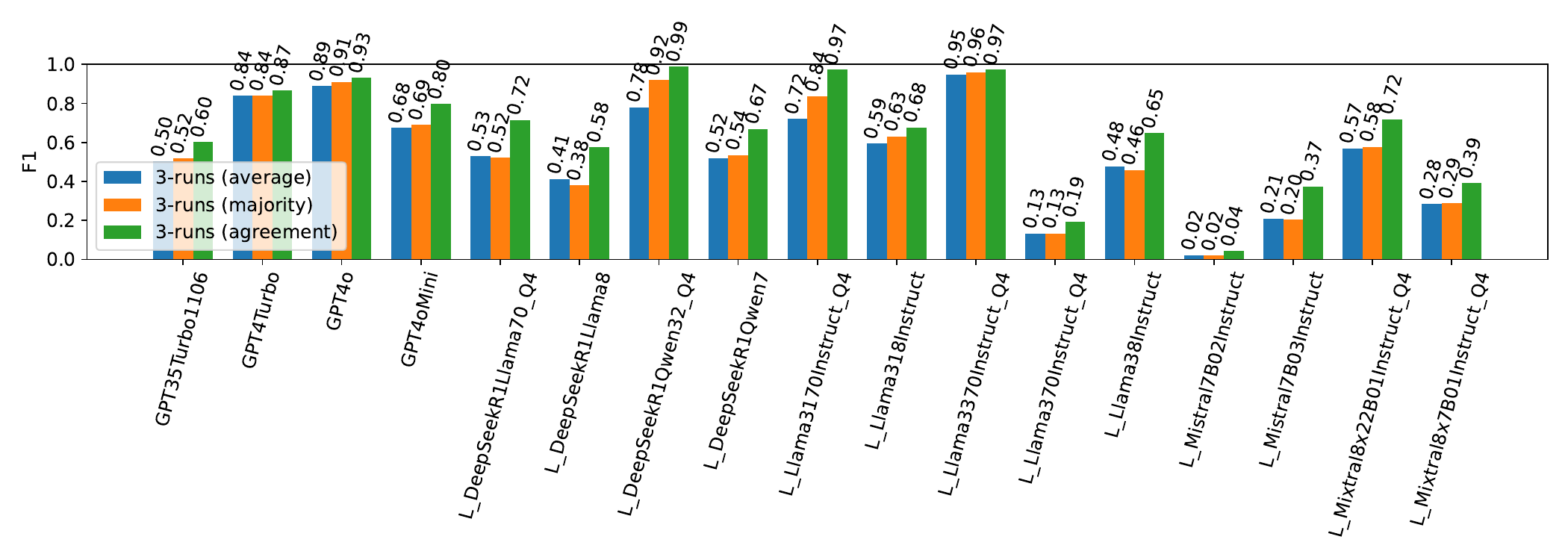}
  }
  \vspace{-1em}
  \caption{Single-judge performance under repeated querying. For each LLM judge, the barplots report F1 scores using the 3-runs average, majority voting, and strict agreement across three runs.}
  \label{fig:nondeterminism_per_model}
\end{figure*}

\subsection{Metrics}
We evaluated each judge as a binary classifier that flagged whether an artifact was incorrect. The primary metric we report is the F1 score. We computed a confusion matrix using the original questions, which we treated as ground-truth correct, and the injected-defect questions, which we treated as ground-truth incorrect. A correct artifact predicted as \texttt{correct} was counted as a \textbf{True Negative~(TN)}, whereas a correct artifact predicted as \texttt{incorrect} was counted as an FP. An incorrect artifact predicted as \texttt{incorrect} was counted as a \textbf{True Positive~(TP)}, whereas an incorrect artifact predicted as \texttt{correct} was counted as an FN. From $(TP, FP, FN)$, we computed precision and recall, and then derived the F1 score using the standard definition.

\section{Results}
\label{sec:results}

\subsection{RQ1. Single-Judge Performance under Repeated Querying}
We first report the results of single LLM judges to examine how repeated querying with different aggregation strategies affected performance. This analysis serves as the baseline for the rest of this section because it shows both the absolute performance of individual judges and the extent to which majority voting and agreement changed their behavior across repeated runs.

\textbf{Figure~\ref{fig:nondeterminism_per_model}} reports the F1 scores for each LLM judge when executed three times, using the mean of the three single-run F1 scores, majority voting across the three runs, and agreement across the three runs. Across all models, we observed that majority voting yielded only a small average improvement over the 3-runs average baseline, about +0.02 F1, whereas agreement yielded a larger average improvement of about +0.12 F1. This pattern was not uniform across judges, but agreement was generally the stronger strategy in this setting.

For OpenAI judges, agreement produced consistent but moderate gains. The F1 score of GPT35Turbo1106 increased from 0.50 under the 3-runs average to 0.60 under agreement, GPT4Turbo increased from 0.84 to 0.87, GPT4o increased from 0.89 to 0.93, and GPT4oMini increased from 0.68 to 0.80. Majority voting remained close to the 3-runs average for these judges. For example, GPT4Turbo stayed at 0.84 under both views, whereas GPT4o performed only slightly better from 0.89 to 0.91.

For DeepSeek judges, agreement often improved F1 scores substantially, whereas majority voting sometimes reduced it slightly. The F1 score of DeepSeekR1Qwen32 increased from 0.78 under the 3-runs average to 0.99 under agreement, and DeepSeekR1Qwen7 increased from 0.52 to 0.67. In contrast, the performance of DeepSeekR1Llama70 dropped slightly under majority voting from 0.53 to 0.52, but increased to 0.72 under agreement. DeepSeekR1Llama8 showed a similar pattern, decreasing from 0.41 to 0.38 under majority voting, but increasing to 0.58 under agreement.

For Llama judges, the gains from agreement varied more strongly across models. Llama3170Instruct increased from 0.72 under the 3-runs average to 0.97 under agreement, while Llama3370Instruct was already strong and remained high, moving from 0.95 to 0.97. Smaller or weaker Llama variants remained less effective overall. Llama370Instruct increased only from 0.13 to 0.19, whereas Llama38Instruct increased from 0.48 to 0.65. These results suggest that agreement was especially helpful when the base judge's decisions were unstable but still capable of producing useful signals.

For Mistral judges, the performance remained lower in this setting, even when agreement helped. The F1 score of Mistral7B02Ins-truct remained near zero, increasing from 0.02 under the 3-runs average to 0.04 under agreement, and Mistral7B03Instruct increased from 0.21 to 0.37. Among the stronger Mistral-family judges, the F1 score of Mixtral8x22B01Instruct increased from 0.57 to 0.72 and Mixtral8x7B01Instruct increased from 0.28 to 0.39. These results reflect that agreement improved robustness for single judges in our study, but the magnitude of the gain still depended on the underlying strength and consistency of the LLM judge.

\begin{tcolorbox}[
                  colback=gray!5, colframe=black!60, left=1pt, right=1pt, top=1pt, bottom=1pt,
                  title={\textbf{Answer to RQ1}}]
Strict agreement consistently improved single-judge performance, with an average F1 improvement of +0.12 over the 3-runs average. Majority voting provided only a marginal average improvement of +0.02. The effect of agreement was largest for judges with high inter-run variability that nonetheless produced individually informative judgments.
\end{tcolorbox}

\begin{figure*}[t]
  \centering
  \resizebox{0.99\textwidth}{!}{
  \includegraphics[width=\columnwidth]{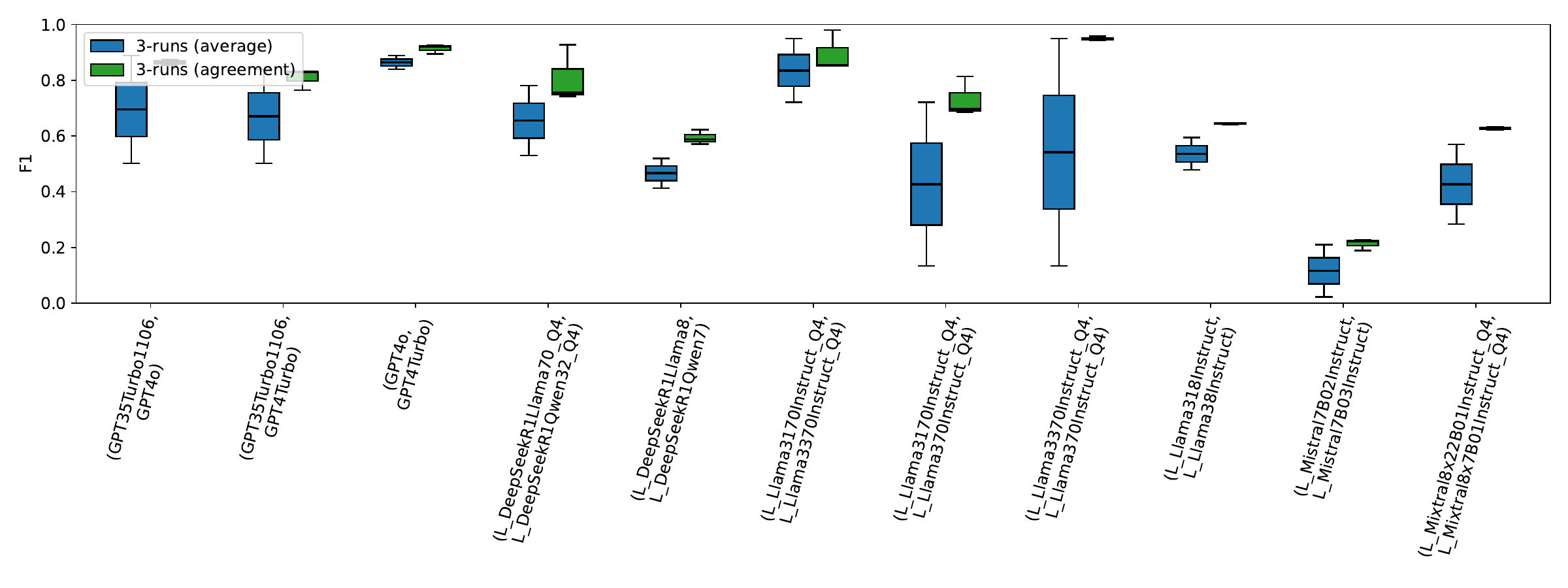}
  }
  \vspace{-1em}
  \caption{Within-family, same-tier 2-LLM ensembles. Each pair combines two LLMs from the same provider family and same tier. Boxplots compare the 3-runs average baseline with 3-runs agreement.}
  \label{fig:pair_tier_gap_same_tier_boxplots}
\end{figure*}

\begin{figure*}[t]
  \centering
  \resizebox{0.99\textwidth}{!}{
  \includegraphics[width=\columnwidth]{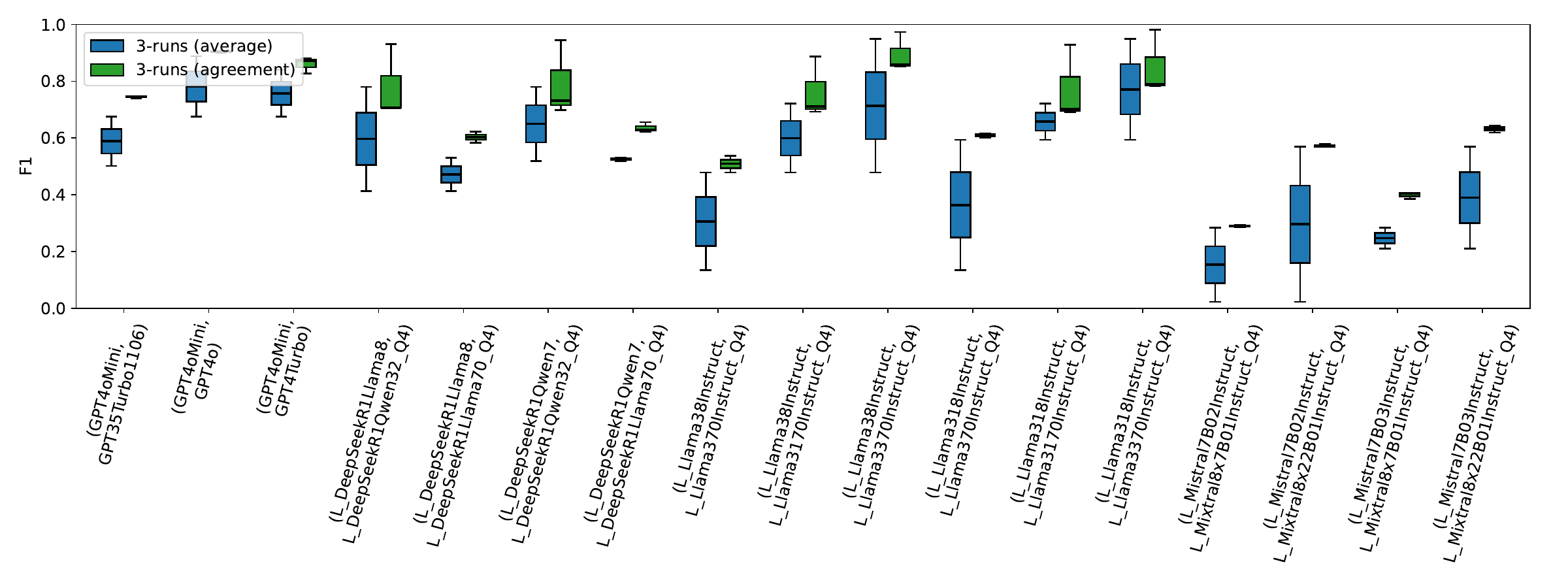}
  }
  \vspace{-1em}
  \caption{Within-family, mixed-tier 2-LLM ensembles. Each pair combines one small and one large LLM from the same provider family. Boxplots compare the 3-runs average baseline with 3-runs agreement.}
  \label{fig:pair_tier_gap_different_tiers_boxplots}
\end{figure*}

\subsection{RQ2. Within-Family Ensembles}
We next report ensemble results where all judges came from the same LLM provider family. We first examine 2-judge configurations within the same tier, then 2-judge configurations across tiers within the same family, and finally 3-judge within-family ensembles. This analysis examines whether complementarity can emerge even when diversification is restricted to a single provider family.

\textbf{Figure~\ref{fig:pair_tier_gap_same_tier_boxplots}} reports the F1 distributions across three runs for 2-judge ensembles built within the same LLM family and within the same tier, comparing the 3-runs average with 3-runs agreement. Across almost all within-family pairs, agreement yields a higher median F1 than the average. The largest gains appear for the Llama and Mistral pairs. For example, F1 score of Llama-3.3-70B with Llama-3-70B increased from a median of 0.54 under the average to 0.95 under agreement, and Mixtral-8x22B with Mixtral-8x7B increased from 0.42 to 0.83. In contrast, the OpenAI pairs already performed strongly under both views, so the improvement from agreement is smaller in absolute terms. For instance, F1 score of GPT-4o with GPT-4-Turbo moved from 0.85 to 0.92. The weakest case remained the Mistral-7B pair, where both views stayed low at 0.22 and 0.25. These results suggest that, within the same family and tier, agreement was most helpful when the paired judges were individually less stable.

\begin{figure*}[t]
  \centering
  \resizebox{0.99\textwidth}{!}{
  \includegraphics[width=\columnwidth]{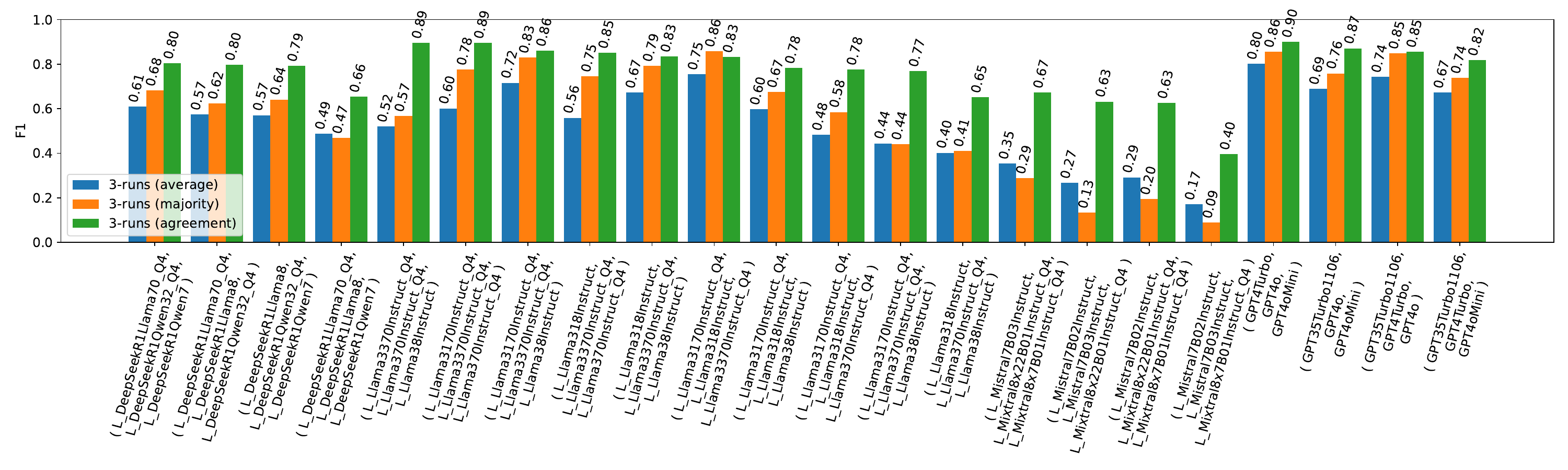}
  }
  \vspace{-1em}
  \caption{Within-family 3-LLM ensembles. Each group corresponds to a 3-LLM ensemble drawn from a single provider family. Barplots report the baseline member average, majority voting, and strict agreement.}
  \label{fig:ensembles_within_family}
\end{figure*}

\begin{figure*}[t]
  \centering
  \resizebox{0.99\textwidth}{!}{
  \includegraphics[width=\columnwidth]{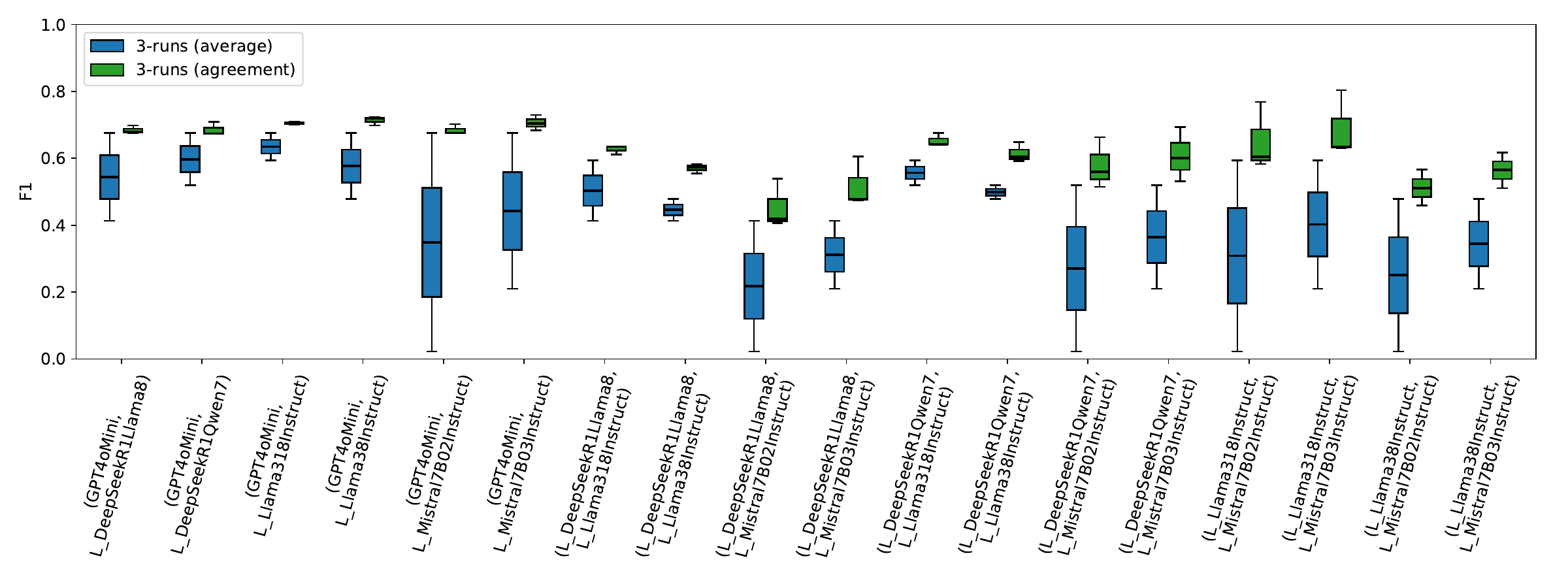}
  }
  \vspace{-1em}
  \caption{Small-tier 2-LLM ensembles across provider families. Each pair combines two small-tier LLMs from different providers, and boxplots compare the 3-runs average baseline with 3-runs agreement.}
  \label{fig:pair_tier_small_gap_boxplots}
\end{figure*}

\textbf{Figure~\ref{fig:pair_tier_gap_different_tiers_boxplots}} compares 2-judge ensembles built within the same family but across different tiers, using three repeated runs per setting and reporting F1 score under the 3-runs average and 3-runs agreement. Across all pairs, the median F1 ranged from 0.15 to 0.78 for the average and from 0.29 to 0.90 for agreement. In most cases, agreement scores remained higher. For example, the ensemble of GPT4oMini and GPT4o reached a median F1 of 0.90 under agreement, compared with 0.78 under the average. A similar pattern appears for GPT4oMini and GPT4Turbo, where the median increased from 0.76 to 0.87. Within the Llama family, pairs that combined a small tier also perform well under agreement. For instance, Llama38Instruct with Llama3370Instruct reached a median of 0.86 under agreement, compared with 0.71 under the average. The largest relative gains again appear when the average is low. For example, F1 score of Mistral7B02Instruct with Mixtral8x22B01Instruct increased from a median of 0.30 to 0.57. These results reflect that mixed-tier within-family combinations can still benefit substantially from agreement, especially when one of the two judges is weaker or less stable.

\textbf{Figure~\ref{fig:ensembles_within_family}} summarizes 3-judge ensembles built within a single provider family and compares three views per ensemble, namely the mean of the member judges as the baseline, majority voting, and agreement. Across all 22 within-family triples, the median F1 score increased from 0.573 for the baseline to 0.658 for majority and to 0.800 for agreement. The same ordering holds within each provider family. For OpenAI, the median F1 increased from 0.716 to 0.803 to 0.863. For Meta, they increased from 0.578 to 0.710 to 0.833. For DeepSeek, they increased from 0.573 to 0.632 to 0.795. MistralAI remained the weakest family at baseline, with a median F1 score of 0.280, and majority dropped further to 0.164, but agreement still increased to 0.629. This pattern suggests that stricter consistency was particularly useful when the underlying judges were less stable. The strongest within-family 3-judge ensembles under agreement were GPT4Turbo, GPT4o, and GPT4oMini at 0.901 for OpenAI, and Llama3370Instruct, Llama370Instruct, and Llama38Instruct at 0.895 for Meta. The best DeepSeek 3-judge ensemble reached an F1 score of 0.804. Taken together, these results reflect that within-family diversification was already useful in this study, but its benefit depended on both the strength of the family and the aggregation rule, with agreement consistently giving the strongest results.

\begin{tcolorbox}[
                  colback=gray!5, colframe=black!60, left=1pt, right=1pt, top=1pt, bottom=1pt,
                  title={\textbf{Answer to RQ2}}]
Within-family ensembles showed improved performance under agreement across all provider families. For 3-judge within-family ensembles, the median F1 increased from 0.57 to 0.80 under agreement. Same-tier and mixed-tier 2-judge pairings also improved, with the largest gains observed for pairs where the constituent judges exhibited high inter-run variability.
\end{tcolorbox}

\begin{figure*}[t]
  \centering
  \resizebox{0.99\textwidth}{!}{
  \includegraphics[width=\columnwidth]{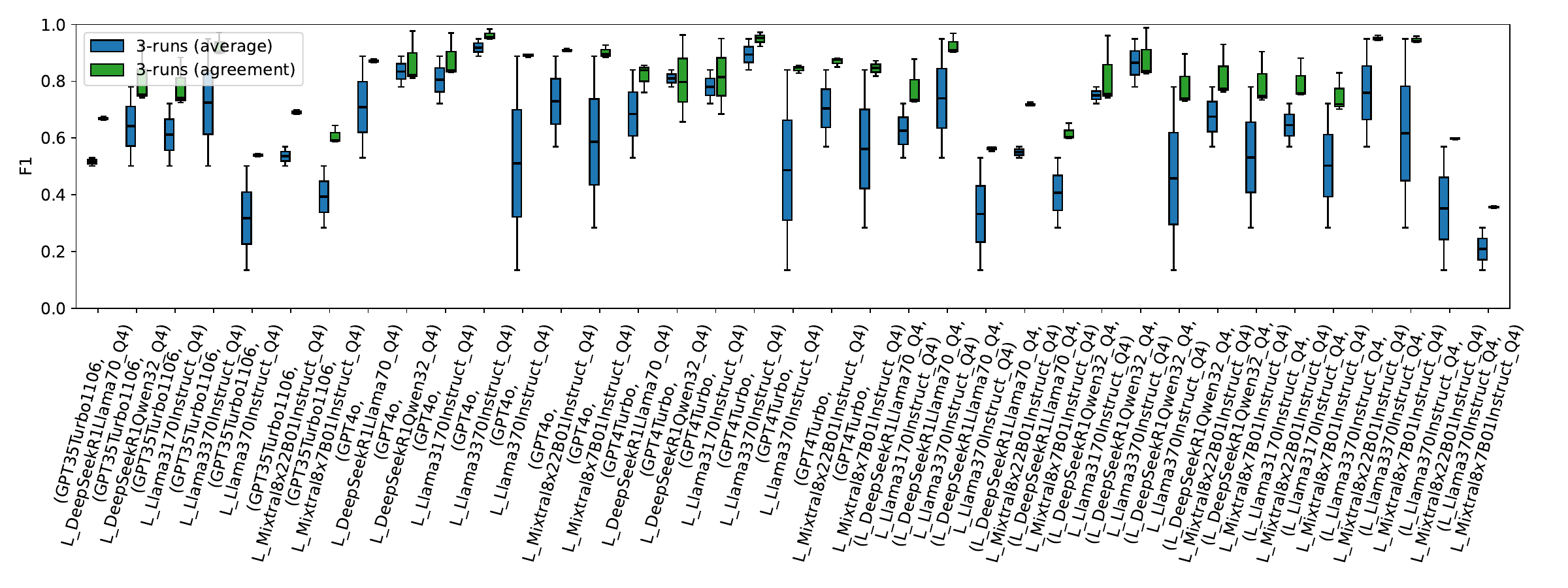}
  }
  \vspace{-1em}
  \caption{Large-tier 2-LLM ensembles across provider families. Each pair combines two large-tier LLMs from different providers, and boxplots compare the 3-runs average baseline with 3-runs agreement.}
  \label{fig:pair_tier_large_gap_boxplots}
  \vspace{-0.5em}
\end{figure*}

\begin{figure*}[t]
  \centering
  \resizebox{0.99\textwidth}{!}{
  \includegraphics[width=\columnwidth]{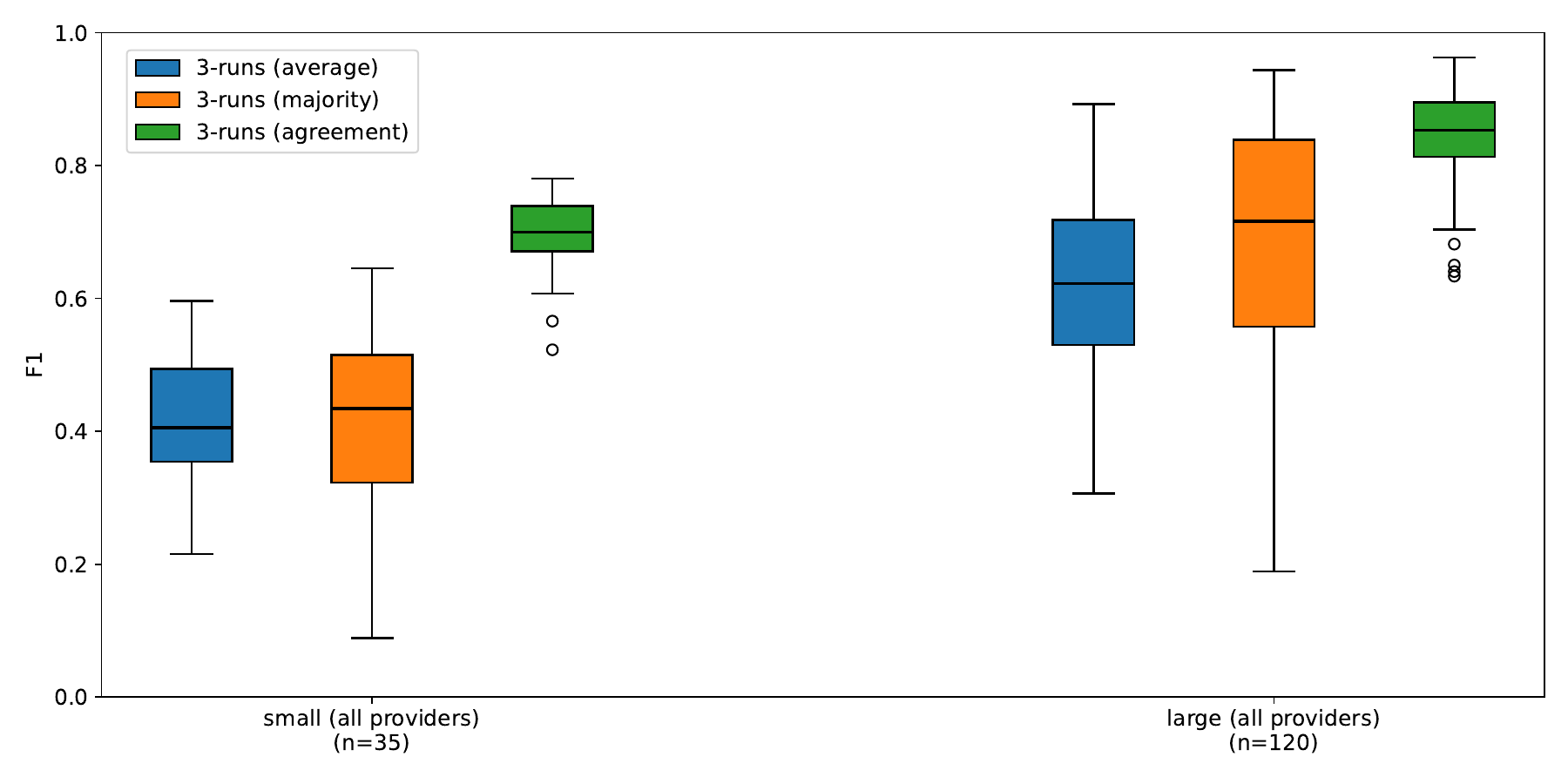}
  }
  \vspace{-1em}
  \caption{Performance distributions for 3-LLM ensembles within the small and large tiers. Boxplots compare the baseline member average, majority voting, and strict agreement across all provider combinations in each tier.}
  \label{fig:tier_boxplots_overall}
  \vspace{-0.5em}
\end{figure*}

\subsection{RQ3. Within-Tier Ensembles}
We next report ensemble results where the member LLMs came from the same tier. We first examine 2-LLM ensembles in the small tier, then 2-LLM ensembles in the large tier, and finally compare the overall tier-level distributions for 3-LLM ensembles. This analysis examines whether LLM capacity was associated with stronger ensemble behavior, and whether agreement remained useful within each tier.

\textbf{Figure~\ref{fig:pair_tier_small_gap_boxplots}} shows that the agreement-based ensemble was consistently stronger than the 3-runs average baseline across all small-tier LLM pairs. The baseline medians ranged from 0.25 to 0.63 F1 score, whereas the agreement medians ranged from 0.51 to 0.72 F1. The largest gains appeared when one LLM was less stable on its own. For example, F1 score achieved by GPT4oMini + Mistral7B02Instruct increased from a median of 0.35 under the baseline to 0.68 under agreement, Llama318Instruct + Mistral7B02Instruct increased from 0.31 to 0.60, and Llama38Instruct + Mistral7B02Instruct increased from 0.25 to 0.51. In contrast, when the baseline was already relatively strong, the gain was smaller. For instance, F1 score achieved by GPT4oMini + Llama318Instruct moved from 0.63 to 0.70. These results reflect that, within the small tier, agreement was a reliable way to improve robustness and reduce sensitivity to run-to-run variation.

\textbf{Figure~\ref{fig:pair_tier_large_gap_boxplots}} shows that the agreement-based ensemble was again stronger than the 3-runs average baseline for almost all large-tier LLM pairs. The baseline F1 score medians ranged from 0.21 to 0.92, whereas the agreement medians ranged from 0.36 to 0.95 F1. The largest gains appeared when a stronger LLM was paired with a weaker or less stable one. For example, F1 score of GPT4o + Llama370Instruct increased from a median of 0.51 under the baseline to 0.89 under agreement, GPT4Turbo + Llama370Instruct increased from 0.49 to 0.85, and Llama3370Instruct + Mixtral8x7B01Instruct increased from 0.62 to 0.94. In contrast, when both LLMs were already strong, agreement provided little benefit and sometimes reduced the median slightly. For instance, DeepSeekR1Qwen32 + Llama3370Instruct moved from 0.86 to 0.83, and GPT4o + DeepSeek-R1Qwen32 moved from 0.83 to 0.82. These results suggest that, within the large tier, agreement was most helpful when one member introduced unstable decisions, while its benefit was more limited when the pair was already stable at a high baseline.

\begin{figure*}[t]
  \centering
  \resizebox{0.99\textwidth}{!}{
  \includegraphics[width=\columnwidth]{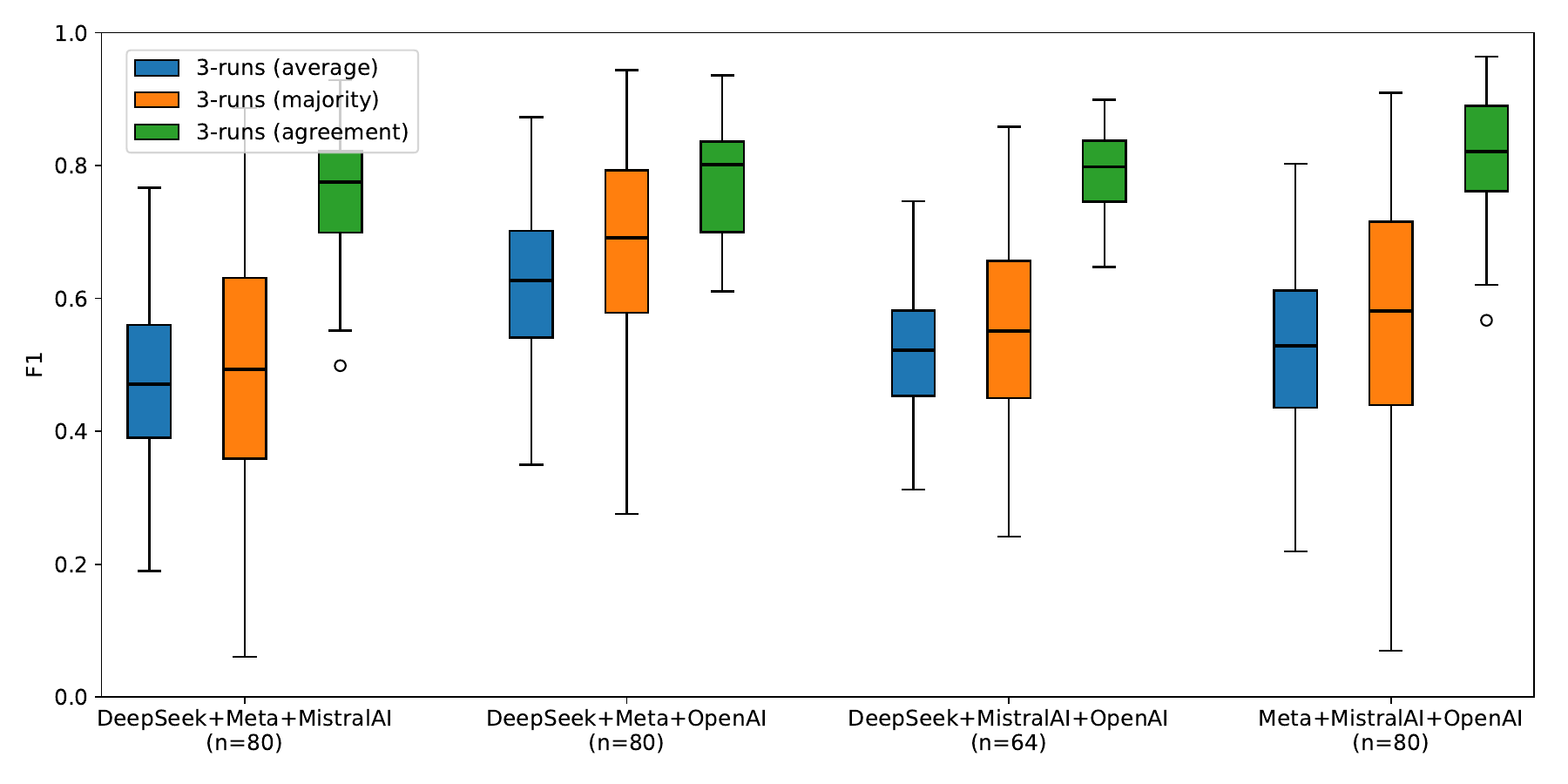}
  }
  \vspace{-1em}
  \caption{Cross-family 3-LLM ensembles. Each group summarizes ensembles whose members come from three different providers. Boxplots compare the baseline member average, majority voting, and strict agreement.}
  \label{fig:across_family_boxplots}
  \vspace{-1em}
\end{figure*}

\textbf{Figure~\ref{fig:tier_boxplots_overall}} summarizes ensemble performance by tier and shows that the large-tier LLMs had higher F1 distributions than the small-tier LLMs under all three aggregation views. In the small tier, the median F1 score increased from 0.41 under the baseline to 0.44 under majority and to 0.70 under agreement, with values spanning 0.22-0.59 for the baseline and 0.52-0.78 for agreement. In the large tier, the median increased from 0.62 under the baseline to 0.72 under majority and to 0.85 under agreement, with the baseline spanning 0.31-0.89 and agreement spanning 0.63-0.96. These results suggest that stronger LLMs yielded stronger ensembles, while agreement remained the strongest aggregation strategy in both tiers.

\begin{tcolorbox}[
                  colback=gray!5, colframe=black!60, left=1pt, right=1pt, top=1pt, bottom=1pt,
                  title={\textbf{Answer to RQ3}}]
Large-tier ensembles consistently outperformed small-tier ensembles across all aggregation strategies. Under agreement, the median F1 reached 0.85 for large-tier and 0.70 for small-tier 3-judge ensembles. Majority voting yielded smaller gains in both tiers. Agreement remained the most effective aggregation strategy regardless of capacity tier.
\end{tcolorbox}

\subsection{RQ4. Cross-Family Ensembles}
We finally report 3-LLM ensembles whose members came from three different providers. This analysis examines whether broader provider-level diversification leads to stronger and more trustworthy judging performance than the within-family and within-tier configurations.

\textbf{Figure~\ref{fig:across_family_boxplots}} compares these cross-family ensembles under the baseline, majority voting, and agreement. Across all four provider combinations, agreement yielded the strongest distributions. Over all plotted ensembles, the overall median F1 score increased from 0.53 under the baseline to 0.58 under majority voting and to 0.79 under agreement. The same pattern also held at the level of provider combinations. The baseline median F1 scores ranged from 0.47 to 0.63, the majority medians ranged from 0.49 to 0.69, and the agreement medians ranged from 0.76 to 0.82.

Among the four combinations, DeepSeek + Meta + OpenAI had the highest baseline and majority median F1 scores, at 0.63 and 0.69, respectively. In contrast, Meta + MistralAI + OpenAI had the highest agreement median F1 scores at 0.82. These results suggest that cross-family diversification was associated with consistently strong agreement-based performance in this study, and that agreement remained the most trustworthy aggregation strategy when combining LLMs from different providers.

\begin{tcolorbox}[
                  colback=gray!5, colframe=black!60, left=1pt, right=1pt, top=1pt, bottom=1pt,
                  title={\textbf{Answer to RQ4}}]
Cross-family diversification yielded consistently strong performance under agreement, with the overall median F1 improving from 0.53 to 0.79. Majority voting improved the median to only 0.58. Agreement was the most effective aggregation strategy across all four provider combinations studied.
\end{tcolorbox}

\section{Discussion}
\label{sec:discussion}
The results of this study show that the effectiveness of LLM-based judging depends on both the aggregation strategy and the composition of the ensemble. We discuss these findings and their implications below.

Repeated querying was beneficial only when paired with a \textbf{strict aggregation strategy}. Running the same LLM judge multiple times exposed meaningful non-determinism, but majority voting brought only limited benefit, whereas agreement more clearly improved robustness. This suggests that repeated querying is not inherently beneficial. Its value appeared to come from filtering inconsistent judgments rather than from averaging over multiple calls. Repeated querying may be worth the additional cost only when missed defects are sufficiently costly to justify a stricter decision policy.

Agreement functioned as a \textbf{risk-control mechanism} rather than as a general-purpose aggregation strategy. Agreement consistently favored caution by treating disagreement as a reason to flag the artifact as incorrect. This made it especially suitable for judging tasks where an FN can be more harmful than a conservative FP that is later reviewed by a human. At the same time, agreement can be overly conservative for tasks where recall is more important than cautious filtering. The choice of aggregation strategy therefore depends on the operational goal of the judging task.

\balance

\textbf{Diversification} of ensemble composition was beneficial, but not all diversification choices were equally effective. Within-family ensembles already benefited from agreement, which suggested that complementarity can emerge even when all judges come from the same provider family. Across-family ensembles provided the most consistently strong agreement-based performance in our study. This suggests that provider-level diversity may be more effective than adding more judges from the same provider when the goal is to achieve a trustworthy judgement. A small ensemble with judges from different providers may therefore be more effective than a larger ensemble where all judges share the same provider.

Large-tier ensembles were generally stronger than small-tier ensembles, and the best overall configurations included already capable judges. At the same time, smaller judges still contributed meaningfully. Under agreement-based designs, they improved ensemble performance when paired with stronger judges. This suggests that ensemble construction should consider not only the individual strength of each judge, but also whether the \textbf{combination reduces shared errors}.

The patterns observed in this study position LLM-based judging as a practical \textbf{support mechanism} for filtering potentially defective artifacts before downstream use. Agreement-based designs appeared most useful when the cost of missing a defect outweighed the cost of flagging a correct artifact for human review. These findings do not suggest that LLM-based judging can replace human oversight, but rather that it can make automated assessment more trustworthy when the design favors consistency.

\section{Threats to Validity}
\label{sec:threats}
This section discusses the main threats that may affect the interpretation and generalizability of our findings, organized under construct, internal, and external validity.

\textbf{Construct validity.} We evaluated defect detection using a controlled mutation that replaced the designated correct answer with a distractor, while leaving the rest of the question unchanged. This design helped us isolate a single defect type. In some cases, replacing the correct answer may have created additional effects, such as ambiguity or implausibility, which means that some injected defects may not reflect only the intended transformation. We reduced this threat by using a simple and consistent transformation across all questions, by preserving the question statement, answer options, and context, and by treating the original questions as ground-truth correct and the transformed questions as ground-truth incorrect by construction. Our findings should therefore be interpreted as evidence about this specific defect type, rather than as covering all possible forms of incorrectness.

\textbf{Internal validity.} Results can be sensitive to prompt wording, response-format requirements, and normalization rules used to map an LLM response to a binary judgment. Non-determinism is another internal threat, since the same LLM judge can produce different outputs on repeated runs. We address this by running each configuration 3 times and by reporting aggregation strategies (majority voting and agreement) in addition to the average scores. However, we do not claim to remove non-determinism completely. Finally, some LLM outputs may not have matched the expected binary format clearly enough to be parsed into a judgment. In such cases, the normalization and exclusion decisions could affect the confusion-matrix counts and the reported F1 scores.

\textbf{External validity.} The generalizability of our findings is limited by the scope of the experimental setup. We evaluated judging performance on text-only structured questions from the ScienceQA dataset and created incorrect questions through one controlled transformation. We also focused on a single defect type. In addition, the study covered 17 LLM judges from four providers and compared repeated querying and ensembles under one prompt structure and response format. For these reasons, our findings should be interpreted as evidence for this specific experimental configuration. The same patterns may not necessarily hold for other datasets, multimodal questions, other defect types, other prompting strategies, or future LLMs with different capabilities.

\section{Conclusion}
\label{sec:conclusion}
In this study, we investigated whether repeated querying and ensembling can mitigate non-determinism in LLM-based judges. Using 17 LLMs from four provider families, we evaluated single judges, repeated querying with aggregation, and multi-judge ensembles on 2,071 structured questions with known ground truth. We compared three aggregation strategies, namely averaging, majority voting, and strict agreement. Across all evaluated configurations, strict agreement was the most effective, improving the median F1 from 0.57 to 0.80 for within-family 3-judge ensembles. Majority voting provided only limited benefit. Large-tier ensembles consistently outperformed small-tier ensembles, with agreement improving the median F1 to 0.85 for large-tier and 0.70 for small-tier 3-judge ensembles. Repeated querying was beneficial only when paired with a strict aggregation strategy. Under agreement, inconsistency across repeated runs itself served as a signal, whereas majority voting merely averaged over the individual verdicts. Diversified ensembles, especially across provider families, were associated with stronger performance in comparison to relying on a single judge. Across-family diversification was more effective than adding more judges from the same provider, suggesting that a small cross-provider ensemble may outperform a larger one where all judges share the same characteristics. These findings suggest that LLM-based judgement can be made more trustworthy when the design favors consistency over permissive acceptance. In future work, we plan to evaluate additional defect types, alternative prompt structures, and the generalizability of these patterns to other judging tasks beyond the scope of this study.

\newpage
\bibliographystyle{IEEEtran}
\bibliography{references}

\end{document}